\documentclass[aps,prl,reprint,showpacs,superscriptaddress,letterpaper]{revtex4-2}
\usepackage{graphicx,color}
\usepackage{amssymb}
\usepackage{amsmath}
\usepackage{amsfonts}
\usepackage{mathdots}
\usepackage{hyperref}
\usepackage{epsfig}
\usepackage{multirow}
\usepackage{mathrsfs}
\usepackage{braket}
\usepackage{bm}
\usepackage{tensor}
\usepackage{tikz}
\usepackage{mathrsfs}
\usepackage{mathalpha}
\usepackage{slashed}
\usepackage{booktabs,tabularx}
\usepackage{xcolor}

\DeclareMathAlphabet{\dal}{U}{dutchcal}{m}{n}
\DeclareMathAlphabet{\scr}{U}{boondox-scr}{m}{n} 

\usetikzlibrary{calc, positioning, arrows.meta}
\usetikzlibrary{decorations.pathmorphing} 
\usetikzlibrary{arrows.meta,shapes.geometric}

\def\im{{\sf {i}}}
\def\pa {{\partial}}
\def\a{{\alpha}}
\def\b{{\beta}}
\def\o{{\omega}}
\def\d{{\delta}}

\def\o{{\omega}}
\def\s{{\sigma}}
\def\t{{\tau}}

\def\O{{\Omega}}

\definecolor{prlnavy}{RGB}{0, 75, 135}
\definecolor{prlred}{RGB}{213, 94, 0}
\definecolor{prlredfill}{RGB}{253, 238, 228}
\definecolor{prlblue}{RGB}{0, 114, 178}
\definecolor{prlbluefill}{RGB}{230, 243, 250}
\definecolor{leggray}{RGB}{45, 55, 72}

\hypersetup{linkcolor=prlnavy,citecolor=prlnavy,urlcolor=prlnavy}
\tikzset{
    tnbox/.style={
        draw,
        rectangle,
        rounded corners=1.8pt,
        line width=0.65pt,
        minimum size=5.2mm,
        inner sep=0pt,
        font=\small
    },
    tnred/.style={
        tnbox,
        draw=prlred!90!black,
        fill=prlredfill,
        text=black
    },
    tnblue/.style={
        tnbox,
        draw=prlblue!90!black,
        fill=prlbluefill,
        text=black
    },
    tnleg/.style={
        draw=leggray,
        line width=0.75pt,
        line cap=round,
        line join=round
    },
    tnidx/.style={
        inner sep=1.2pt,
        font=\scriptsize,
        text=black
    },
    tnwave/.style={
        decorate,
        decoration={snake, amplitude=0.65mm, segment length=2.2mm},
        draw=leggray,
        line width=0.7pt
    }
}

\newcommand{\tensorr}{
    \mathrel{\text{\begin{tikzpicture}[scale=0.9, baseline=-0.5ex , every node/.style={transform shape}, wave/.style={decorate, decoration={snake, amplitude=1mm, segment length=3mm}, thick}]
        \node[tnred] (A) at (0,0) {$\partial$};
        \node[left=0.1mm of A.south west]  {$n$};
        \node[right=0.1mm of A.south east]  {$n$};
    \end{tikzpicture}}}
}

\newcommand{\nvpan}{
    \mathrel{\text{\begin{tikzpicture}[scale=0.9, baseline=-0.5ex , every node/.style={transform shape}, wave/.style={decorate, decoration={snake, amplitude=1mm, segment length=3mm}, thick}]
        \node[tnblue] (A) at (0,0) {${\cal V}$};
        \node[tnblue, right=0.3cm of A] (B) {$\pa$};
        \draw[thick] (A.south east) -- (B.south west);
        \node[left=0.1mm of A.south west]  {$n$};
        \node[right=0.1mm of B.south east]  {$n$};
    \end{tikzpicture}}}
}

\newcommand{\npavn}{
    \mathrel{\text{\begin{tikzpicture}[scale=0.9, baseline=-0.5ex , every node/.style={transform shape}, wave/.style={decorate, decoration={snake, amplitude=1mm, segment length=3mm}, thick}]
        \node[tnblue] (A) at (0,0) {${\cal V}^\dagger$};
        \node[tnblue, left=0.3cm of A] (B) {$\pa$};
        \draw[thick] (B.south east) -- (A.south west);
        \node[left=0.1mm of B.south west]  {$n$};
        \node[right=0.1mm of A.south east]  {$n$};
    \end{tikzpicture}}}
}

\newcommand{\vegavp}{
    \mathrel{\text{\begin{tikzpicture}[scale=1, baseline=-0.5ex , every node/.style={transform shape}, wave/.style={decorate, decoration={snake, amplitude=1mm, segment length=3mm}, thick}]
        \node[tnbox] (A) at (0,0) {$V$};
        \node[tnbox, right=0.5cm of A] (B) {${\cal P}$};
        \draw[thick] (A.east) -- (B.west);
        \draw[wave]  (B.east) -- ++(1,0) node[right] {$\varepsilon,\omega$};
    \end{tikzpicture}}}
}

\newcommand{\taureo}{
    \mathrel{\text{\begin{tikzpicture}[scale=1.0, baseline=-0.5ex , tensor/.style={rectangle, draw, minimum size=8mm, thick, fill=blue!10},wave/.style={decorate, decoration={snake, amplitude=1mm, segment length=3mm}, thick}, label font/.style={font=\scriptsize, inner sep=2pt}]
    \node[tnblue] (A) at (0,0) {$\tau$};
    \node[tnblue, right=0.2cm of A] (B) {$\partial$};
    \draw[thick] (A.south east) -- (B.south west) coordinate[pos=0.5] (mid);
    \draw[wave]  (A.south) -- ([yshift=-0.5cm]A.south) node[below] {$\varepsilon, \o$};
    \draw[thick, {Stealth}-] (B.north) -- ([yshift=0.3cm]B.north)  node[above] {$j$};
    \node[label font, left=0.1mm of A.south west]  {$n$};
    \node[label font, right=0.1mm of B.south east] {$n$};
\end{tikzpicture}}}
}

\newcommand{\rtaueo}{
    \mathrel{\text{\begin{tikzpicture}[scale=1.0, baseline=-0.5ex , tensor/.style={rectangle, draw, minimum size=8mm, thick, fill=blue!10},wave/.style={decorate, decoration={snake, amplitude=1mm, segment length=3mm}, thick}, label font/.style={font=\scriptsize, inner sep=2pt}]
    \node[tnblue] (B) at (0,0) {$\partial$};
    \node[tnblue, right=0.2cm of A] (A) {$\tau$};
    \draw[thick] (B.south east) -- (A.south west) coordinate[pos=0.5] (mid);
    \draw[wave]  (A.south) -- ([yshift=-0.5cm]A.south) node[below] {$-\varepsilon, \o$};
    \draw[thick, {Stealth}-] (B.north) -- ([yshift=0.3cm]B.north)  node[above] {$j$};
    \node[label font, left=0.1mm of B.south west]  {$n$};
    \node[label font, right=0.1mm of A.south east] {$n$};
\end{tikzpicture}}}
}

\newcommand{\frakv}{
    \mathrel{\text{\begin{tikzpicture}[scale=1.0, baseline=-0.5ex , tensor/.style={rectangle, draw, minimum size=8mm, thick, fill=blue!10},wave/.style={decorate, decoration={snake, amplitude=1mm, segment length=3mm}, thick}, label font/.style={font=\scriptsize, inner sep=2pt}]
    \node[tnblue] (A) at (0,0) {$v$};
    \node[tnblue, right=0.2cm of A] (B) {$o$};
    \draw[thick] (A.south east) -- (B.south west) coordinate[pos=0.5] (mid);
    \draw[wave]  (B.south) -- ([yshift=-0.5cm]B.south) node[below] {$-\varepsilon, \o$};
    \draw[thick, -{Stealth}] (A.north) -- ([yshift=0.3cm]A.north)  node[above] {$\a$};
    \draw[thick, {Stealth}-] (B.north) -- ([yshift=0.3cm]B.north)  node[above] {$\b,\o$};
    \node[label font, left=0.1mm of A.south west]  {$n$};
    \node[label font, right=0.1mm of B.south east] {$m$};
\end{tikzpicture}}}
}

\newcommand{\dalv}{
    \mathrel{\text{\begin{tikzpicture}[scale=1.0, baseline=-0.5ex , tensor/.style={rectangle, draw, minimum size=8mm, thick, fill=blue!10},wave/.style={decorate, decoration={snake, amplitude=1mm, segment length=3mm}, thick}, label font/.style={font=\scriptsize, inner sep=2pt}]
    \node[tnblue] (A) at (0,0) {$o$};
    \node[tnblue, right=0.2cm of A] (B) {$v$};
    \draw[thick] (A.south east) -- (B.south west) coordinate[pos=0.5] (mid);
    \draw[wave]  (A.south) -- ([yshift=-0.5cm]A.south) node[below] {$\varepsilon, \o$};
    \draw[thick, -{Stealth}] (A.north) -- ([yshift=0.3cm]A.north)  node[above] {$\a,\o$};
    \draw[thick, {Stealth}-] (B.north) -- ([yshift=0.3cm]B.north)  node[above] {$\b$};
    \node[label font, left=0.1mm of A.south west]  {$m$};
    \node[label font, right=0.1mm of B.south east] {$n$};
\end{tikzpicture}}}
}

\begin{document}

\title{Dynamical Orbital Magnetoelectric Polarizability}

  \author{Zhi-Kai Li}
\affiliation{Department of Physics, The Hong Kong University of Science and Technology, Clear Water Bay, Hong Kong SAR, China}

  \author{Zhi-Chun Ouyang}
    \affiliation{Department of Physics, The Hong Kong University of Science and Technology, Clear Water Bay, Hong Kong SAR, China}
    
\author{Jin-Xin Hu}\thanks{jxhu@tias.ac.cn}
 \affiliation{Tsientang Institute for Advanced Study, Zhejiang 310024, China}
 \affiliation{Department of Physics, The Hong Kong University of Science and Technology, Clear Water Bay, Hong Kong SAR, China}
 \author{K. T. Law}\thanks{phlaw@ust.hk}
\affiliation{Department of Physics, The Hong Kong University of Science and Technology, Clear Water Bay, Hong Kong SAR, China}
\affiliation{New Cornerstone Science Lab, Department of Physics, The Hong Kong University of Science and Technology, Clear Water Bay, Hong Kong SAR, China}

    \date{December 13, 2026}

\begin{abstract}
Orbital magnetoelectric coupling describes the response of orbital magnetization to an electric field and provides a manifestation of quantum geometry in Bloch electrons, with the quantized response of topological insulators as a paradigmatic example. Here we develop a theoretical framework for dynamical orbital magnetoelectric polarizability (DOMP) in time-reversal-invariant systems based on the time--momentum quantum geometry of Bloch states. We show that a time-varying gate electric field can induce a dynamical magnetoelectric response in multilayer systems when allowed by the crystal symmetries. The response arises from quantum-geometric effects associated with the layer degree of freedom and the time-dependent drive. Applying this framework to a low-energy model of rhombohedral multilayer graphene, we find that the calculated DOMP depends sensitively on the band gap and layer number. Our results connect DOMP to time--momentum quantum geometry and suggest a route to controlling orbital responses in layered materials.
\end{abstract}
	\pacs{}
	\maketitle
	
{\color{blue}\emph {Introduction.}}---The interplay between electric and magnetic degrees of freedom gives rise to some of the most intriguing phenomena in condensed matter physics~\cite{purcell2013electricity,jiles2015introduction,coey2010magnetism,cullity2011introduction}. In particular, modern quantum and semiclassical theories have revealed that orbital magnetization in Bloch electrons is closely connected to band topology and quantum geometry~\cite{vanderbilt2018berry,bernevig2022progress,thonhauser2005orbital,ceresoli2006orbital,xiao2010berry,xiao2006berry,shi2007quantum,topp2022orbital,hanke2016role,resta2010electrical,bianco2013orbital,chang2008berry}. These developments have also motivated interest in topological magnetoelectric (ME) and gyrotropic magnetic effects~\cite{zhong2016gyrotropic,xiang2025intrinsic,paul2025gyrotropic,wang2020optical}, which have potential applications in spintronics, including high-density magnetic memory and quantum information processing~\cite{wu2011electrical,hu2019opportunities,gong2013magnetoelectric,azimi2014helical}. Specifically, the Chern-Simons orbital ME coupling manifests as a topological $\theta$ term in the electromagnetic response of three-dimensional crystalline insulators~\cite{1:Essin:2009vl,1:Li:2010wy,1:Sekine:2021vu}. When either time-reversal ($\mathcal{T}$) or inversion ($\mathcal{P}$) symmetry is preserved, $\theta$ is quantized to $0$ or $\pi$ (modulo $2\pi$), with $\theta=\pi$ corresponding to a nontrivial topological magnetoelectric response~\cite{2:Dziom:2017uh,2:Lei:2024vc,2:Liu:2020tg,2:Mei:2024tj,2:Wang:2015tg,morimoto2015topological}

\begin{figure}
    \centering
    \includegraphics[width=1\columnwidth]{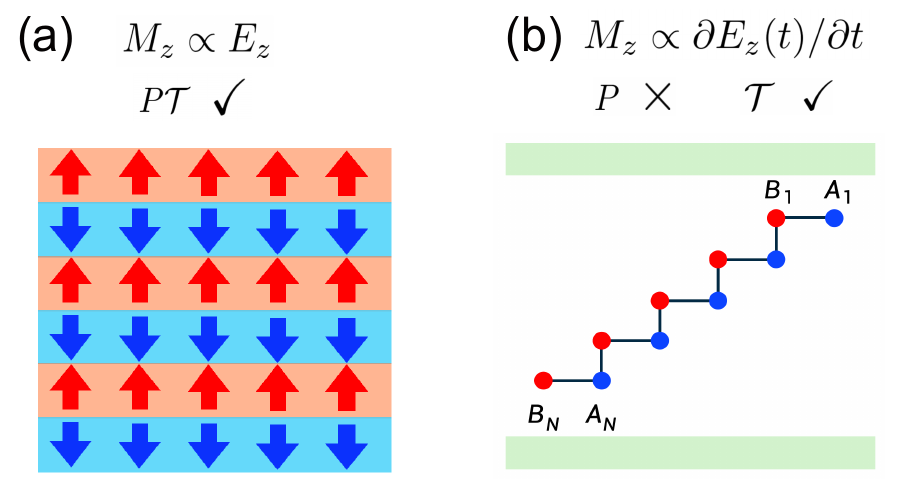}
    \caption{Schematic illustration of linear magnetoelectric (ME) coupling induced by a gate electric field in multilayer materials. (a) Static response in $\mathcal{PT}$-symmetric antiferromagnetic multilayers, with the induced magnetization $M_z$ proportional to $E_z$. (b) Proposed dynamical response in ${\cal T}$-invariant multilayer graphene, with $M_z$ proportional to $dE_z/dt$ when allowed by the crystal symmetries.}
\label{fig:fig1}
\end{figure}

The conventional static linear ME response is subject to strict symmetry constraints: it requires the breaking of both inversion and time-reversal symmetries~\cite{3:Zhang:2019vt,hu2026orbital}. This statement concerns the ordinary static response; the quantized topological contribution discussed above requires separate consideration. A representative ${\cal PT}$-symmetric layered platform is the antiferromagnetic topological material $\mathrm{MnBi}_2\mathrm{Te}_4$ [Fig.~\ref{fig:fig1}(a)], in which a half-quantized ME coefficient of $e^2/2h$ has been discussed~\cite{2:Mei:2024tj,qiu2025observation}. In ${\cal T}$-invariant multilayer graphene [Fig.~\ref{fig:fig1}(b)], the conventional static linear ME response is forbidden in the absence of interaction-driven symmetry breaking. A dynamical response proportional to the time derivative of the electric field is, however, compatible with time reversal because both the orbital magnetization and $d\bm E/dt$ are ${\cal T}$ odd. We therefore investigate a dynamical mechanism in which a time-varying displacement field induces orbital magnetization, subject to the remaining crystal-symmetry constraints.

Using a time-dependent Schrieffer--Wolff transformation, we develop a framework for describing Bloch-band geometry under an oscillating field. We extend the orbital magnetoelectric response to the dynamical regime and derive an expression for the intrinsic dynamical orbital magnetoelectric polarizability (IDOMP). A time-varying field induces a dynamical position shift of Bloch electrons, giving rise to interband geometric contributions to the ME response. These contributions can be expressed in a parameter space that combines crystal momentum with the time-dependent drive. This framework connects the geometry of driven Bloch states to a dynamical ME response that is compatible with ${\cal T}$ symmetry.

{\color{blue}\emph {General scheme for dynamical response tensors.}}---To describe the electronic response to an external drive, we write the time-dependent Hamiltonian as $H(t) = H_0 + V(t)$, where \(H_0\) is the unperturbed Hamiltonian and \(V(t)\) is a time-dependent perturbation. We assume a sufficiently low driving frequency that the response is governed by adiabatic evolution and virtual interband transitions, with no real optical excitations. We use a time-dependent Schrieffer--Wolff (SW) transformation to construct the perturbative response. A basis rotation generated by \(S(t)\) yields the transformed Hamiltonian
\begin{equation}
    \tilde{H} = e^{-S(t)} H e^{S(t)} - \im \hbar e^{-S(t)} \pa_t e^{S(t)}. \label{HSTrans}
\end{equation}
Solving perturbatively for $S(t)$ in Eq.~\eqref{HSTrans}, we obtain the dynamical Berry connection 
\begin{equation}
    \begin{aligned}
    	\tilde{\bm r}_{\omega, n} &= \bm r_{n} + \braket{n|{\cal V}_{n} {\cal J}|n} + \braket{n|{\cal J}{\cal V}_{n}^\dagger|n}\\
        &= \tensorr + \nvpan + \npavn, \label{MixShiftr}
    \end{aligned}
\end{equation}
where $\ket{n}:=\ket{u_n}$ is the $n$th cell-periodic Bloch eigenstate of $H_0$, $\bm{{\cal J}} = \im \bm{\nabla}_{\bm k}$ is the infinitesimal generator of translations in momentum space, $\bm r_{n}=\braket{u_n | \bm{{\cal J}} u_n}$ is the static Berry connection, ${\cal V}_n = V(t){\cal P}_{\o\setminus n} = V(t)\sum_{i\neq n} \frac{\ket{i}\bra{i}}{\epsilon_{ni} + \hbar \omega} =\ \vegavp$ is a linear transformation with the energy denominator $\varepsilon_{ni}+ \hbar \o = \varepsilon_n - \varepsilon_i + \hbar\o$. 

We organize these coefficients using Penrose graphical notation. Each boxed node represents a tensor, with the enclosed symbol identifying its type, and links between nodes represent tensor contractions. A red background allows diagonal matrix elements in the contraction, whereas a blue background excludes them. Dummy indices are suppressed for clarity.

The dynamical correction to $\bm r_{n}$ can be expressed in terms of the time--momentum quantum metric (tmQM), constructed from the temporal connection $\tau_{mn} = \braket{m_{\rm SW}(t)|\im \hbar \pa_t |n_{\rm SW}(t)}$ as
\begin{equation}
	\mathfrak{T}^{j,\o}_{n} =\sum_{i\neq n} \frac{\tau_{ni} r_{in}^{j} + \tau_{in} r_{ni}^{j}}{\epsilon_{ni} +\hbar \o} = \taureo + \rtaueo,
\end{equation}

where the SW-dressed state is given by $\ket{n_{\rm SW}(t)} = \ket{n} + \sum_{i\neq n} V_{in} e^{-\im \o t}\ket{i}/\varepsilon_{ni}$. We take the driving potential to have the form $V(t) = V(\o) e^{\im \o t} + V(-\o) e^{-\im \o t} = 2V(\o) \cos(\o t)$. The first-order SW transformation then yields two contributions to the dynamical shift. From Eq.~\eqref{HSTrans}, the off-diagonal matrix elements of the first-order SW generator satisfy $-S_{mn}^{(1)}(t) = V_{mn}(t)/\varepsilon_{nm} + \im \hbar \pa_t S_{mn}^{(1)}(t)/\varepsilon_{nm}$. The first term gives the instantaneous, quasistatic contribution. The second gives the nonadiabatic correction and introduces an additional factor of $\o$ in the frequency domain. Separating the quasistatic and dynamical perturbative corrections in Eq.~\eqref{MixShiftr}, we obtain $\d \bm r^\o_n = \braket{n|{\cal V}_{n} {\cal J}|n} + \braket{n|{\cal J}{\cal V}_{n}^\dagger|n} = \d \bm r_n^{\rm ins} + \d \bm r_n^{\rm dyn} $, where $\d \bm r_n^{\rm ins} = 2\cos(\o t)\sum_{i\neq n} \left(  V_{ni}\bm r_{in}  +  V_{in} \bm r_{ni}  \right)/\varepsilon_{ni}$. The dynamical component $\d \bm r_n^{\rm dyn}$ is determined by the tmQM:
\begin{equation}
    \d \bm r_n^{\rm dyn} = \sum_{\o,i\neq n} \frac{\hbar \o e^{-\im \o t} V_{in} \bm r_{ni} +\hbar \o e^{\im \o t} V_{ni}\bm r_{in}  }{\varepsilon_{in} (\varepsilon_{ni} +\hbar \o)} = -\bm{\frak T}_n^{\slashed{\o}},
\end{equation}
where $\slashed{\o}$ denotes the summation over the two frequency components $\pm \o$.

For a perturbation linear in the generalized displacement, $V(\o) = \bm Q \cdot \bm q$, the position shift can be expressed in terms of covariances of generators as
\begin{equation}
    \d \bm r^{\o}_{n} = 2\cos(\o t) {\rm Cov}^{\rm A}_{n(\bm F)} (\bm {{\cal J}}, {\cal F}) + \hbar {\rm Cov}^{\rm A}_{n(\bm L, t)} (\bm{{\cal G}}, {\cal Q}),
\end{equation}
where ${\cal F} = \bm F \cdot \pa_{\bm F}$, $\bm {{\cal G}} = \im \pa_{\bm L}$, and ${\cal Q} = \pa_t$ act in the force, auxiliary-dipole, and time parameter spaces, respectively. Here, $\bm F$ is the $n$th-band expectation value of the generalized force $\bm F = -\frac{\d H}{\d \bm q}$ defined in terms of the generalized displacement operator $\hat{\bm q}$. The quantity ${\rm Cov}_{m}({\cal A},{\cal B})$ is the covariance between operators ${\cal A}$ and ${\cal B}$, evaluated in the state $\ket{m}$, and ${\rm A}$ denotes antisymmetrization. The perturbed states are $\ket{n(\bm Q)} = \ket{n} + \sum_{m\neq n} \frac{\bm Q \cdot \bm q_{mn} }{\varepsilon_{nm}} \ket{m}$ for a generalized force $\bm Q$, and $\ket {n(\bm Q, t)} = \ket{n(\bm Q)} + \sum_{i\neq n} V_{in} e^{-\im \o t}\ket{i}/(\hbar \o + \varepsilon_{ni})$.

Physically, $\d{\bm r}_{\omega}$ describes the field-induced position shift of Bloch electrons and encodes the quantum geometry of the Bloch states. Its quasistatic component follows the instantaneous driving field, while its dynamical component is governed by the tmQM. To leading order in frequency, the dynamical component is proportional to the time derivative of the driving potential.

{\color{blue}\emph {IDOMP from mixed-space quantum geometry.}}---We now apply this perturbative framework to the linear orbital magnetization response $M^\mu(\bm E) - M^\mu(\bm 0) = \chi^{\mu\nu}(t) E_\nu$ for a perturbation $V = \bm Q \cdot {\bm q} = e \bm E \cdot {\bm o}$, where $e$ is the coupling constant and $\bm E = \bm E(t)$ is the external electric field, $E_\nu$ is the amplitude of the oscillation field. All the time variation factors are contained in the quantity $\chi(t)$.
To lowest order in the driving-field amplitude, the tmQM enters the intrinsic nonadiabatic contribution $\bm M^{(1,{\rm dyn})}_{\O}$ through
\begin{equation}
    \bm M^{(1,{\rm dyn})}_{\O} = \sum_n \int \frac{d^d\bm k}{(2\pi)^d} \frac{e}{\hbar} f_0(\varepsilon_n) \bm{\mathfrak{T}}^{\slashed{\o}}_{n} \times \bm {\nabla}_{\bm k} \varepsilon_n.
\end{equation}
Here, $f_0(\varepsilon)=[1+e^{\beta(\varepsilon-\mu)}]^{-1}$ is the Fermi--Dirac distribution, $\beta=(k_{\rm B}T)^{-1}$, and $\mu$ is the chemical potential. The intrinsic dynamical orbital magnetoelectric polarizability can be decomposed as $\chi^{\mu\nu} = \chi_{m}^{\mu\nu}+\chi_{\delta m}^{\mu\nu}-\chi_{\O}^{\mu\nu}-\chi_{\delta \O}^{\mu\nu}$, with
\begin{align}
    \chi_{\delta m}^{\mu\nu}&= \int \frac{d^d\bm k}{(2\pi)^d} \sum_n \left[e (\mathfrak{M}^{\mu\nu}_{nn}+ {\cal M}_{nn}^{\mu\nu}+{\mathscr M}_{nn}^{\mu\nu}) f_0\right],\label{Eq_chidm} \\ 
	\chi_{\delta \O}^{\mu\nu}&= \int \frac{d^d\bm k}{(2\pi)^d} \sum_n e \frac{e}{\hbar}\epsilon_{\mu \a\b}  {\frak G}^{\a\nu}_{n} \pa^{\b} \varepsilon_n f_0,\label{Eq_chidO}
\end{align}
where ${\frak G}^{\mu\nu}_{n} = \sum_{i\neq n} \left(o^\nu_{ni}r^\mu_{in} \frac{e^{\im \o t}}{\varepsilon_{ni} +\hbar \o} + r^\mu_{ni}o^\nu_{in} \frac{e^{-\im \o t}}{\varepsilon_{ni} +\hbar \o}  \right)$ is the dynamical quantum metric. The three terms entering $\chi_{\delta m}^{\mu\nu}$ are
\begin{align}
	\mathfrak{M}^{\mu\nu}_{nn} &= \sum_{i\neq n} \left(\frac{o^\nu_{ni} m^\mu_{n;in}}{\varepsilon_{ni} +\hbar \o} e^{\im \o t} + \frac{{m}_{n;ni}^\mu o^\nu_{in}}{\varepsilon_{ni} +\hbar \o} e^{-\im \o t} \right), \\
    {\cal M}_{nn}^{\mu\nu} &= \frac{e}{2\hbar} \sum_{m\neq n} (\bm v_{nm} \times \bm{\dal{v}}^{\nu}_{mn})^\mu,\\
	\mathscr{M}_{nn}^{\mu\nu} &= \frac{e}{2\hbar} \sum_{m\neq n} (\bm {\frak v}_{nm}^{\nu} \times \bm {v}_{mn})^\mu,
\end{align}
where the intermediate local orbital magnetic moment operator is given by $\hat{\bm m}_{n;ab} =\frac{\im e}{2} \sum_{i\neq n} \bm v_{ai}\times \bm v_{ib}/\varepsilon_{ni}$ for $a=n$ or $b=n$.
The interband coherence terms are
\begin{align}
	\mathfrak{v}^{\a\b}_{nm} &= \sum_{i\neq m} v^\a_{ni} \frac{e^{-\im \o t} }{\varepsilon_{mi} +\hbar \o} o^{\b}_{im} = \frakv,
\end{align}
\begin{align}
    \dal{v}^{\a\b}_{mn} &= \sum_{i\neq m} o^{\a}_{mi} \frac{e^{\im \o t} }{\varepsilon_{mi} +\hbar \o} v^{\b}_{in} = \dalv.
\end{align}

These expressions describe the intrinsic dynamical ME response within the stated perturbative regime and can also be obtained using time-dependent perturbation theory (see Supplemental Material). The formalism applies straightforwardly to other dynamical response tensors through an appropriate choice of the perturbation operator.

{\color{blue}\emph {Two-band application to multilayer graphene.}}---In layered van der Waals materials, the interlayer coupling usually pushes the interior bulk states to high energies, leaving a single pair of low energy bands localized primarily on the outermost layers near the Fermi level. Because the calculated DOMP tensors scale inversely with the interband energy differences, contributions involving higher energy remote bands are parametrically suppressed. We therefore evaluate the DOMP within an effective two-band model in the low-frequency regime $|\hbar\omega| \ll |\epsilon_{mn}|$. For such layered systems subject to a time-dependent gate modulation, the out-of-plane electric $E_z(t) = E_0 \cos(\o t)$ couples to the layer-polarization operator and induces a harmonic interlayer potential $D = ed\,E_z(t) = ed\,E_0 \cos(\omega t)$, where $d$ denotes the effective separation between the outermost layers.

 Use the Hamiltonian $H(W,D) = H_0(\bm k,W) +D {\bm p}$, focusing on the IDOMP contribution linear in frequency ($\propto \hbar \omega$). The energy scale $W$ is introduced to describe the gap between effective two bands. At this order, the relevant terms are $\chi_{\d m}$ and $\chi_{\d \Omega}$, which give

\begin{widetext}
\begin{equation}
	\begin{aligned}
	    \chi^{\mu\nu}_{{\cal H}^{2}}&= ed \frac{e}{2\hbar} \hbar\o \sin(\o t) \int \frac{d^d\bm k}{(2\pi)^d} \frac{\epsilon_{\mu \a\b}}{\varepsilon_{12}\varepsilon_{21}}\left[\pa^\a \varepsilon_{21} (p_{12} r^\b_{21}+r^\b_{12} p_{21}) (f_0(\varepsilon_1) + f_0(\varepsilon_2) +\frac{2}{\beta \varepsilon_{12}}(g_0(\varepsilon_1) - g_0(\varepsilon_2))) \right],
	\end{aligned}
\end{equation}
\end{widetext}
where $g_0(\varepsilon) = \log (1+e^{-\beta(\varepsilon-\mu)})$ is the logarithmic Fermi factor associated with the Fermi--Dirac distribution $f_0(\varepsilon)$, and we have taken the perturbation operator $\bm o = \bm p$ and $p_{ij} = \braket{i|\bm p|j}$ is a matrix element of the layer-polarization operator $\bm p$. 

This response admits a physical interpretation in terms of virtual interband transitions with a characteristic timescale $\tau \sim \hbar/|\varepsilon_{12}| \sim \hbar/W$. In the strict static limit($T=2\pi/\o \to \infty$ and $\tau/T \to 0$), this dynamical contribution vanishes, which is consistent with conventional response in zero frequency. For a slow varying drive with finite $\tau/T \ll 1$, the system probes a field change $\delta E_z(t) \sim \t \pa_tE_z(t)$ over the time window $\tau$, yielding the heuristic estimate $M_z(E(t)) - M_z(0) \sim \chi_0 \d E_z(t) \sim \chi_0 \tau \pa E_z(t)/\pa t$, where $\chi_0$ denotes the static polarizability scale. Provided $\chi_0$ varies weakly with $W$, this directly gives the scaling $\d M_z \propto \frac{1}{W} \pa E_z(t)/\pa t$. 

\begin{figure}
    \centering
    \includegraphics[width=1\linewidth]{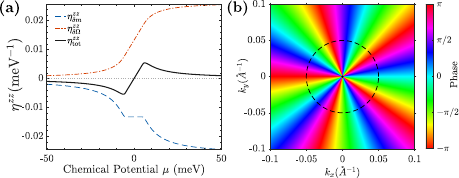}
    \caption{(a) IDOMP amplitude of the single valley for the model in Eq.~\eqref{SimHam} with $N_l ={\cal N}= 5$ at $T= 0.8\,{\rm K}$. (b) Phase of the holomorphic function $f(z) = z^{\cal N}$ with ${\cal N} = N_l = 5$. Color indicates the phase, from $-\pi$ to $\pi$.}
    \label{fig:fig2}
\end{figure}

To describe the IDOMP response in the multilayer graphene, we first consider a general two-band Hamiltonian
\begin{equation}
    H_{0}=\varepsilon_0(\bm k) \s_0 + \Re(\Delta(\bm k)) \s_x - \Im(\Delta(\bm k)) \s_y +U\sigma_z,
    \label{Ham_0}
\end{equation}
where $\varepsilon_0(\bm k)$ is the scalar dispersion, $\Delta(\bm k)$ is the complex interband coupling, and $U=W$ is an inversion-breaking potential. Here, $\s_0$ is the identity matrix and $\boldsymbol{\sigma}=(\sigma_x,\sigma_y,\sigma_z)$ denotes the Pauli matrices. We analytically evaluate the IDOMP for a chemical potential in the gap. Defining the IDOMP amplitude $\eta^{\mu\nu}$ by $\chi^{\mu\nu} = \eta^{\mu\nu} ed \frac{e}{2\hbar} \hbar\o \sin(\o t) $, we obtain the following contributions at zero temperature in $d$ spatial dimensions:
\begin{align}
    \eta^{\mu z}_{\d m, {\rm gap},T=0} &= \int_{\mathbb R^d_{\bm k}} \im \left[{\bm \nabla} |\Delta|^2 \times \frac{{\bm \nabla} \Delta^\dagger \Delta - \Delta^\dagger {\bm \nabla} \Delta}{16(U^2+|\Delta|^2)^{5/2}}\right],\\
    \eta^{\mu z}_{\d \Omega,{\rm gap},T=0} &=\int_{\mathbb R^d_{\bm k}} \im \mu \left[{\bm \nabla} |\Delta|^2 \times  \frac{\Delta^\dagger {\bm \nabla} \Delta - {\bm \nabla} \Delta^\dagger \Delta}{16(U^2+|\Delta|^2)^{3}}\right],
\end{align}
where $\int_{\mathbb R^d_{\bm k}} \equiv \int \frac{d^d\bm k}{(2\pi)^d} $.

\begin{figure}
    \centering
    \includegraphics[width=1\linewidth]{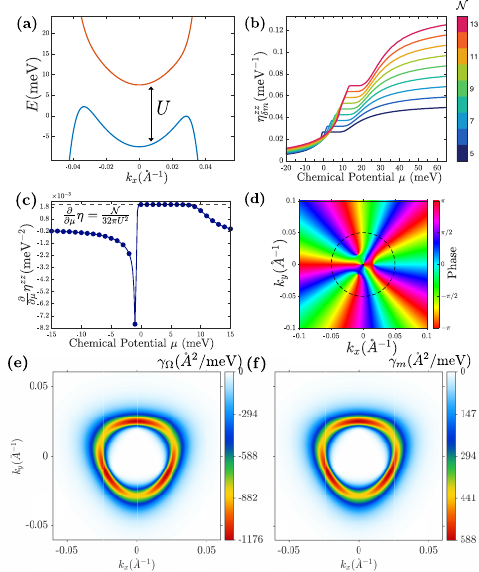}
    \caption{(a) Effective band dispersions near the ${\rm K}$ valley in multilayer graphene, described by Eqs.~\eqref{Ham_0} and \eqref{Ham_Cou}. (b) Magnitude of the IDOMP amplitude for $N_l ={\cal N}= 5,\ldots,13$ at $T=0.8\,{\rm K}$. (c) Chemical-potential derivative of the amplitude for $N_l=5$ at $T=0.8\,{\rm K}$. (d) Phase of the complex function $\Delta(k_x,k_y)$. (e),(f) Momentum-space distributions of the integrands $\gamma_{\O}$ and $\gamma_m$, respectively, defined by $\eta = \int_{{\mathbb R}_{\bm k}^{2}}(\gamma_{\O} + \gamma_m)$ at zero temperature.} 
    \label{fig:fig3}
\end{figure}

We next write $\Delta = \rho e^{\im \phi}$ and express the integrand in differential-form notation to analyze its phase winding. In two spatial dimensions, $d=2$, and for $U>0$, Stokes' theorem converts the integral over $\mathbb R_{\bm k}^2$ into a boundary integral in the infinite-radius limit. At zero temperature, this yields
\begin{equation}
    \eta^{zz}_{\d m, {\rm gap}, T=0} =  \frac{\cal N}{12 \pi U}. \label{AmpInGm}
\end{equation}
The asymptotic phase winding is ${\cal N}=\pm \deg \Delta$ when the leading term of the complex polynomial $\Delta=\Delta(z,\bar z)$ is holomorphic or antiholomorphic, respectively. Here, $\deg\Delta$ denotes the polynomial degree, and the corresponding leading terms are $z^{\deg\Delta}$ and $\bar z^{\deg\Delta}$. This identification follows from differential-form manipulations and the asymptotic holomorphic or antiholomorphic structure; the Poincaré--Lelong formula applies directly in the holomorphic case. We evaluate the Berry-curvature contribution to the IDOMP by the same method. 

The total amplitude is $\eta^{z z}_{{\rm tot}, {\rm gap}, T=0} = \eta^{z z}_{\delta m, {\rm gap}, T=0} + \eta^{z z}_{\delta \Omega, {\rm gap}, T=0} = \frac{1}{\pi} (\frac{{\cal N}}{12U} - \mu \frac{{\cal N}}{32\pi U^2}) $. Its chemical-potential derivative is
\begin{equation}
    \frac{\pa}{\pa \mu}\eta^{z z}_{{\rm tot}, {\rm gap}, T=0} =\frac{\pa}{\pa \mu}\eta^{z z}_{\d \Omega, {\rm gap}, T=0} =  -\frac{{\cal N}}{32 \pi^2 U^2}. \label{AmpInGpatot}
\end{equation}
With a local phase convention in which the off-diagonal matrix elements of the layer-polarization operator are real, we have $p_{12}=p_{21}= 1/(2\sqrt{1 + U^2/|\Delta|^2})$. The operator $\bm p$ is assumed to be even under ${\cal T}$. Whether the resulting IDOMP is nonzero must be determined from the symmetry of the full response tensor, including the remaining crystal symmetries.

We next evaluate the DOMP numerically in the effective two-band model, retaining the higher-order terms in $\Delta(\bm k)$ given in Eq.~\eqref{Ham_Cou}. The resulting amplitude and its chemical-potential derivative are shown in Figs.~\ref{fig:fig3}(b) and (c), respectively. The phase distribution in Fig.~\ref{fig:fig3}(d) resolves the zeros of the nonholomorphic off-diagonal polynomial $\Delta$ within the dashed black circle. Because the highest-degree term of $\Delta$ is (anti-)holomorphic, the asymptotic winding relation ${\cal N} = \pm \deg \Delta$ remains valid in this model, as reflected in the phase distribution outside the circle. 

For a characteristic length $d=1\,{\rm nm}$ and a driving frequency of $20\,{\rm GHz}$, we estimate a two-dimensional polarizability of $10^{-6}\,{\rm S}\cdot{\rm nm}$.

{\color{blue}\emph {Summary and discussion.}}---We have developed a general framework for dynamical orbital magnetization and magnetoelectric polarizability. We identified the quasistatic and dynamical contributions to the Bloch-electron position shift and evaluated the corresponding response tensors for layered systems. The quantum geometric tensor (QGT) characterizes the geometry of the projected Hilbert space and connects topological phases, response phenomena, and quantum information. Its curvature and metric components describe geometric phase accumulation and changes in the wave function across the parameter space, respectively. Extending this geometric description of equilibrium states and static responses to time-dependent perturbations provides a framework for dynamical phenomena near equilibrium.

A time-dependent electric field can induce a dynamical ME response in ${\cal T}$-invariant systems, provided that the remaining crystal symmetries allow it. We illustrated this effect by numerically evaluating the response tensor for a model of multilayer graphene. The induced magnetization reflects the geometry of the projected Hilbert space, suggesting that dynamical ME responses may provide an experimental probe of this geometry.

{\color{blue}\emph {Acknowledgments.}}---We acknowledge the support of the Ministry of Science and Technology, China, The New Cornerstone Foundation, and the Hong Kong Research Grants
Council through Grants No. MOST23SC01-A, No.
RFS2021-6S03, No. C6053-23G, No. AoE/P-701/20,
AoE/P-604/25R, No. 16309223, No. 16311424 and No.
16300325.
\bibliographystyle{apsrev4-1} 
\bibliography{References}

\onecolumngrid
\begin{center}
		\textbf{\large End Matter}\\[.2cm]
\end{center}

\twocolumngrid
\setcounter{equation}{0}
\setcounter{section}{0}
\setcounter{figure}{0}
\setcounter{table}{0}

\renewcommand{\theequation}{A\arabic{equation}}
\renewcommand{\thesection}{ \Roman{section}}

\renewcommand{\thefigure}{S\arabic{figure}}
\renewcommand{\thetable}{\arabic{table}}

{\emph{Appendix A: Effective model of multilayer graphene.}}---To illustrate the properties of the IDOMP, we consider rhombohedral multilayer graphene.
In the pseudospin basis $(A_1,B_5)$ of the low-energy surface sites, the Hamiltonian for $N_l$ layers is written as 
\begin{equation}
    H = \frac{v_0^5}{g_1^4}\left(\begin{matrix}
        0 & \bar \varpi^{N_l}\\
        \varpi^{N_l} &0\\
    \end{matrix}\right) + U\s_z \label{SimHam}
\end{equation}
where $\varpi = \zeta k_x + \im k_y$, $\bar \varpi = \zeta k_x - \im k_y$, $\zeta=\pm 1$ is the valley index, $N_l$ is the number of layers, and $d = 1.4{\rm nm}$ is the distance between layers. Figure~\ref{fig:fig2}(a) shows the DOMP amplitude $\eta^{zz}$ as a function of chemical potential for this model, with both the driving field and the induced magnetization along $z$. Figure~\ref{fig:fig2}(b) shows the phase winding of the off-diagonal polynomial, which determines the in-gap responses in Eqs.~\eqref{AmpInGm} and \eqref{AmpInGpatot}.

To include additional hopping processes, we construct a low-energy two-band Hamiltonian near the ${\rm K}$ and ${\rm K'}$ valleys from the Slonczewski--Weiss--McClure tight-binding model. It takes the form of Eq.~\eqref{Ham_0}, with Pauli matrices acting on the effective layer degree of freedom $(\sigma_z=\pm 1)$. 
The coefficient of $\s_0$ is given by $\varepsilon_{0}(\bm k)=\frac{2v_0v_4}{g_0}(k_x^2+k_y^2)$.
The effective interband coupling includes the different hopping channels and is given by
\begin{align}
    \Delta(\bm k) = \sum_{(n_i)\in {\frak S}} \frac{N!(v_0 \bar\varpi)^{n_1}(v_3 \varpi)^{n_2} }{n_1!n_2!n_3!} \frac{-g_1}{(-g_1)^{N}} (\frac{g_2}{2})^{n_3}
	\label{Ham_Cou}
\end{align}
where ${\frak S} = \set{(n_i)_{i=1}^3 | n_i\in \mathbb N_0,n_1+ 2n_2+ 3n_3 = N_l}$, $N=n_1+n_2+n_3$, $U$ controls the gap near each valley, and $g_i$ and $v_i$ denote the hopping amplitudes and the corresponding velocity parameters for intra- and interlayer processes.
With both valleys included, the model preserves ${\cal T}$ symmetry. We focus on the intrinsic response in this setting.

\begin{table}
\caption{Symmetry transformations of the frequency-linear dynamical quantum metric $({\frak G}^{\a\b,\o^1}_{n})$,
momentum--magnetic quantum metric $(\mathfrak{M}^{\a\b,\o^1}_{nm})$,
interband coherence terms ($\mathcal{M}^{\a\b,\o^1}_{nm}$) and ($\mathscr{M}^{\a\b,\o^1}_{nm}$),
and layer-polarization operator $({p}_{nm}^{\a})$
under inversion $(\mathcal{P})$,
time reversal $(\mathcal{T})$, and $\mathcal{P}\mathcal{T}$ operations.
Here $+ (-)$ denotes even (odd) behavior under the corresponding operation. The notation $\o^1$ indicates an operator contribution ${\frak O}^{\o^1} \propto \o$. }
\label{tab:summary}
\begin{ruledtabular}
\begin{tabular}{cccccc}
 			&  $\mathfrak{G}_{nm}^{\a\b,\o^1}$   &$\mathfrak{M}^{\a\b,\o^1}_{nm}$ &$\mathcal{M}^{\a\b,\o^1}_{nm}$&$\mathscr{M}^{\a\b,\o^1}_{nm}$  &$p_{nm}^{\a}$ \\
 ${\cal P}$ & 				 $+$				&  		 $-$				     &   	$-$						&				$-$				 &			$-$					 \\
 ${\cal T}$ & 				 $-$				&  		 $+$				     &   	$+$						&				$+$				 &			$+$					 \\ 
${\cal PT}$	& 				 $-$     			 &  		 $-$				  &   	$-$						 &				$-$				  &			 $-$				 \\ 
\end{tabular}
\end{ruledtabular}
\end{table}

{\emph{Appendix B: Symmetry analysis.}}---We analyze the symmetry properties of the geometric quantities entering the IDOMP order by order in the driving frequency $\o$. 
For a general operator ${\frak O}$, the tensor components transform as
\begin{equation}
{\frak O}^{\a\b}= \det(g) \varphi(g)_{\beta \beta^{\prime}}{\frak O}^{\a\b'}
\end{equation}
where $g$ is a symmetry operation and $\varphi$ denotes its representation. Table~\ref{tab:summary} summarizes the corresponding symmetry properties. We assume that the driving operator $\bm o$ is odd under ${\cal P}$ and even under ${\cal T}$. The dynamical quantum metric $\mathfrak{G}_{nm}^{\a\b,\o^1}$ is odd under ${\cal T}$. Its contribution to the response must be assessed together with the transformation properties of the remaining factors in the integrand. Computing the Berry-curvature contribution solely from $\bm \nabla_{\bm k} \times \tilde{\bm r}$ using the downfolded eigenstates gives an incomplete perturbative expansion because it omits the transformation of the position operator induced by virtual transitions. therefore, the $\d \bm \Omega$ correction must be retained by consistently correcting both connection factors in $\im \tilde{\bm r}\times \tilde{\bm r}$.

\end{document}